\documentclass[intlimits,twoside,a4paper]{article}

\usepackage[cp1251]{inputenc}

\usepackage[eqsecnum]{cmpj3}

\issue{2026}{29}{4}{43301}
\doinumber{10.5488/CMP.29.43301}
\usepackage{bm}

\title[Separability and quantum concurrence in the two-spin dephasing model]%
{Separability and quantum concurrence in the two-spin dephasing model at various initial system preparations}%
\author[V.~V.~Ignatyuk, A.~R.~Kuzmak, A.~I.~Smetana, Ch.~Samorodov]{V. V.~Ignatyuk\orcid{0000-0003-4021-441X}\refaddr{label1,label2}\thanks{Corresponding author: \email{ignat@icmp.lviv.ua}.},
A.~R.~Kuzmak\orcid{0000-0001-7222-2903}\refaddr{label2},
A.~I.~Smetana\orcid{0009-0007-3793-6901}\refaddr{label2}, Ch.~Samorodov\orcid{0009-0009-0015-8266}\refaddr{label2}}
\addresses{
\addr{label1} Yukhnovskii Institute for Condensed Matter Physics of the National Academy of Sciences of Ukraine, 1~Svientsitskii~Str., 79011 Lviv, Ukraine
\addr{label2} Ivan Franko National University of Lviv, 1 Universytetska Str., 79007 Lviv, Ukraine}


\date{Received 5 August 2026; revised 6 September 2026; accepted 10 September 2026; published 30~December~2026}
\newcommand{\beq}{\begin{equation}}
	\newcommand{\eeq}{\end{equation}}
\newcommand{\bea}{\begin{eqnarray}}
	\newcommand{\eea}{\end{eqnarray}}
\newcommand{\ban}{\begin{eqnarray*}}
	\newcommand{\ean}{\end{eqnarray*}}
\newcommand{\barr}{\begin{array}}
	\newcommand{\earr}{\end{array}}

\renewcommand{\theequation}{\arabic{section}.\arabic{equation}}

\begin{document}

\maketitle

\begin{abstract}
Two quantitative characteristics of the quantum system entanglement --- the negativity and concurrence --- are considered within the dephasing model describing the interaction of two spins with the bosonic thermal bath. 
The analytical expressions are obtained for the negativity and concurrence at one particular initial pure state of the bipartite system. The interrelations between negativity and concurrence are also studied in the long-time limit, when the system was initially in an arbitrary pure state at the additional condition of the complete decoherence. We also consider the initially correlated state of the above system, prepared due to the non-selective measurement of a special kind. It is shown that the correlational contribution to the generalized decoherence function maps the result of the one-spin system. This opens up a perspective to study the relationship between the dynamics of the system purification and that of the system entanglement.
\printkeywords
%
\end{abstract}

\section{Introduction}

Quantum entanglement is a uniquely quantum-mechanical phenomenon and a fundamental resource for quantum information processing \cite{Nielsen2010}. It plays a central role in quantum communication,
quantum cryptography, quantum teleportation, and quantum computing \cite{Nielsen2010,Ekert1991,Bennett1993,Bouwmeester1997}. Entanglement reflects the non-local character of composite quantum systems and arises when the quantum state
of the system cannot be factorized into states of its individual subsystems \cite{Einstein1935,Bell1964,Aspect1982}. For a bipartite system, a pure state is called separable if it can be represented as a direct product of states of the individual subsystems.	
In case such a factorization does not exist, the state is called entangled.
In this case, the quantum correlations between the subsystems cannot be described by classical probability theory and may lead to violations of Bell inequalities \cite{Bell1964,Aspect1982}. The generation, manipulation, and preservation
of entanglement are therefore among the key challenges in the development of quantum technologies.

In realistic physical systems, quantum subsystems are rarely perfectly isolated from their environment. Interaction with an external quantum environment introduces additional dynamics of the system that modifies its evolution
and consequently affects its entanglement properties. In general, the coupling to the environment leads to decoherence and loss of entanglement \cite{BP-Book,Zurek2003}. At the same time, the environment may also
mediate effective interactions between different parts of the system and thereby generate entanglement between initially uncorrelated subsystems \cite{BP-Book,Benatti2003}. Therefore, comprehension of the dynamics
of entanglement in open quantum systems is of both fundamental and practical importance.

It is also important to determine the quantitative characteristics of entanglement in the system. To this end, quantitative measures of entanglement are introduced (for example, see \cite{Horodecki2009}).
For bipartite pure states, one of the most general and widely used measures is the entropy of entanglement \cite{Bennett1996,Popescu1997}. This measure is determined by the von Neumann entropy of one subsystem.

When the quantum system interacts with the external environment, we are dealing with the mixed quantum states. The characterization of entanglement in the mixed states is much more complex.
Several measures of entanglement have been proposed, including the entanglement of formation \cite{Bennett19962}, robustness of entanglement \cite{Vidal1999,Steiner2003}, concurrence \cite{Wootters1998},
negativity \cite{Vidal2002,Plenio2005}, etc. However, an evaluation of many mixed-state entanglement measures requires difficult optimization procedures over all possible pure-state decompositions of the density matrix,
making their computation challenging even for systems of moderate size. Nevertheless, there are systems, where it is possible to analytically calculate the value of the entanglement of their mixed state.
A two qubit system is one of those. For mixed states of two qubits, the most widely used measures are the concurrence \cite{Wootters1998} and the negativity \cite{Vidal2002,Plenio2005}. Both measures have a clear physical interpretation
and can be directly evaluated from the density matrix of the system, making them particularly suitable for investigating the entanglement dynamics of open quantum systems.
In the present work, we employ the concurrence and negativity to characterize the evolution of quantum correlations in the considered spin-boson system.

The dynamics of entanglement depends on the initial state of the quantum system under study. In case we start from the particular pure state as described in \cite{entang}, it is possible to derive the analytic expressions for both the negativity and concurrence. For an arbitrary pure state, only numerical calculation of the above characteristics is possible. 

The situation becomes even more interesting (though much more difficult to handle) if we prepare the bipartite system in the mixed initial state as the result of the non-selective measurement \cite{BP-Book,myPRA2015,overcomplete,myPRA2025}. In such a case and at the strong enough qubit-environment coupling, there are periods of the coherence enhancement at the initial stage of system evolution intertwined by the corresponding time intervals when the decoherence occurs. The above mentioned recoherence/decoherence processes are accompanied by those of the entanglement growth/decrease. It is possible to perform a special kind of the non-selective measurement \cite{myPRA2015}, which ensures a permanent coherence enhancement at short times until the vacuum and thermal fluctuations of the environment interrupt this process leading to the system decoherence. Therefore, an interesting problem appears to study in what way an increase of the system purity is related to the dynamics of entanglement.

It is well-known that the system entanglement can be expressed by the
spin-spin correlation functions~\cite{samar}. Dynamics of the entanglement becomes quite diverse depending on whether the correlations contained in the entangled
states are (or are not) matching to those contained in the reservoir \cite{ficel2015}. On the other hand, there is also another kind of correlations which are introduced into the system at the instant of its preparation (the so-called initial correlations \cite{Morozov2012}). Though these correlations are widely believed to play an important role only at the initial stage of the system evolution \cite{YLK}, they are definitely forming peculiarities of the entanglement behaviour at small and intermediate times. Since we are talking about the spin-environment correlations at the condition that the initial state of the bipartite system is mixed, we face with many-parameter problem of a special interest. An attempt to pursue investigation in this direction can be very promising on the way to establish close relationship between purification of the system and the evolution of its entanglement.

We are touching upon the above mentioned issues in the present article, which is structured as follows. In section~\ref{sec2}, we introduce the dephasing model, which describes the interaction of the spin pair with the bosonic thermal bath, and recall the basic expressions which describe the dynamics of the system coherence. In section~\ref{sec3}, we study the dynamics of the system negativity whereas in section~\ref{sec4} the dynamics of the concurrence. In section~\ref{sec5}, we consider the two-spin dephasing model with initial correlations and derive the conditions, when the ``correlational'' contribution to the coherence dynamics maps this contribution of the one-spin case \cite{myPRA2015,myPRA2025}. In the last section, we summarize the obtained results and point out the directions of possible further investigations.
\newpage
\section{Two-spin dephasing model}\label{sec2}

We consider the dephasing model of two spins interacting with the bosonic environment. The system Hamiltonian is taken to be
\begin{equation}
	\label{H}
	H = H_S + H_B + H_I = \frac{\omega_0}{2} \left(\sigma_z^{(1)} + \sigma_z^{(2)}\right) + \sum_k\omega_kb_k^{\dagger}b_k + \left(\sigma_z^{(1)} + \sigma_z^{(2)}\right)\sum_k(g_k^{*}b_k + g_kb_k^{\dagger}),
\end{equation}
where $\omega_0$ is the energy difference between the two-level states of qubit (we put the Planck constant $\hbar$ equal to one).
The Pauli matrices $\sigma_z^{(1)}=\sigma_z\otimes {\cal I}$ ($\sigma_z^{(2)}= {\cal I}\otimes\sigma_z$), correspond to the 1st (2nd) spin and form the operator of total spin $J_z=\sigma_z^{(1)} + \sigma_z^{(2)}$. The identity matrix ${\cal I}$ acts, correspondingly, in the Hilbert space of the 1st (the 2nd) spin, whereas $\sigma_z$ means the standard one-spin matrix of the  $2\times2$ dimension. We are operating in the basis of $J_z$ eigenstates, denoted by $|m\rangle$, with $J_z |m\rangle=m|m\rangle$. Hereafter, we consider the following eigenvalues and eigenvectors in the two-spin Hilbert space, labelling them for further convenience by integer numbers $k=\{1,\ldots, 4\}$:
\bea\label{ev-ev}
\nonumber
k=1: & m=1, & |\uparrow\uparrow\rangle\leftrightarrow |1\rangle,\\
\nonumber
k=2: & m=0, &  |\uparrow\downarrow\rangle\leftrightarrow|2\rangle,\\
k=3: & m=0, &  |\downarrow\uparrow\rangle\leftrightarrow|3\rangle,\\
\nonumber
k=4: & m=-1, & |\downarrow\downarrow\rangle\leftrightarrow|4\rangle.
\eea
Bosonic creation and annihilation operators $b^{\dagger}_k$ and
$b_k$ in equation~(\ref{H}) correspond to the $k$th bath mode with frequency $\omega_k$,
and $g_k$ are the coupling constants.

The model introduced by the Hamiltonian (\ref{H}) describes pure dephasing processes in the spin-boson system. Since the system Hamiltonian $H_S$ commutes with the total Hamiltonian $H$, there is no energy exchange between the spin system and the environment. Besides, the state population operators also commute with $H$, thus rendering constant values of the diagonal elements of the reduced density matrix $\varrho_S(t)=\mbox{Tr}_B\varrho_{SB}(t)$, which describes the spin system dynamics, while the density matrix $\varrho_{SB}(t)$ corresponds to the composed ($S+B$) system ``two spins in the bath environment''. (Hereafter, we use the denotations $\mbox{Tr}_{B}$  and $\mbox{Tr}_{S}$ for the traces over the bath degrees of freedom and over the spin variables, respectively.) However, the operators $\sigma_x^{(i)}$ and $\sigma_y^{(i)}$, $i=\{1,2\}$, as well as the operators $J_x=\sigma_x^{(1)} + \sigma_x^{(2)}$ and $J_y=\sigma_y^{(1)} + \sigma_y^{(2)}$ of the Cartesian components $x$ and $y$ of total spin, do not commute with $H$ and possess their own time evolution.

The dephasing model is known to be solvable exactly in both dynamic and thermodynamic senses~\cite{Gong2013,myPRA2015,myPRA2025}. It means that the corresponding Heisenberg equations for Pauli operators can be solved explicitly with a subsequent thermal bath averaging. The latter can be performed both when the spin and boson subsystems are taken to be non-correlated and when they are initially prepared in the correlated state as a result of the selective \cite{Morozov2012} or non-selective measurements \cite{myPRA2015,overcomplete,myPRA2025}.

If at the time instant $t=0$ one assums the composed ($S+B$) system to be non-correlated, the initial density matrix reads as
\bea\label{rho-init-noncor}
\varrho_{SB}(0)=\varrho_S\otimes \varrho_B,\qquad \varrho_S=|\psi\rangle\langle\psi|,
\eea
where the spin subsystem is prepared in the pure state described by the state vector
\bea\label{psi}
|\psi\rangle=a |1\rangle+b |2\rangle+c |3\rangle+d |4\rangle,
\eea
whereas the phonon subsystem is chosen to be in the equilibrium state,
\bea\label{rho-B-noncor}
\varrho_B=\frac{1}{Z_B}\exp(-\beta H_B),\qquad {Z_B}=\mbox{Tr}_{B}\exp(-\beta H_B).
\eea
In equation~(\ref{rho-B-noncor}), $\beta=1/k_{\text{B}} T$ means the inverse temperature, and $k_{\text{B}}$ is the Boltzmann constant.

The time evolution of the reduced density matrix $\varrho_S(t)$ can be written down explicitly  \cite{Gong2013} as
\bea\label{rhoS(t)}
[\varrho_S(t)]_{mn}=[\varrho_S(0)]_{mn}\,\, \re^{-\ri\omega_0(m-n)t} \re^{-\ri \Delta(t)(m^2-n^2)} \re^{-\gamma(t)(m-n)^2},
\eea
where 
\bea\label{Delta}
\Delta(t)=4 \sum_k |g_k|^2\left(\frac{\sin(\omega_k t)-\omega_k t}{\omega^2_k}
\right)
\eea
describes an indirect bath induced spin-spin interaction, whereas $\Delta(t)/t$ defines the energy renormalization of the spin system. The generalized decoherence function $\gamma(t)$ describes the coherence loss of the two-spin system due to the vacuum and thermal fluctuations of the environment and reads as
\bea\label{gamma}
\gamma(t)=4 \sum_k |g_k|^2\frac{1-\cos(\omega_k t)}{\omega^2_k}\coth\left(\frac{\beta \omega_k}{2}
\right).
\eea

In the continuum limit of the bath modes, equations~(\ref{Delta})--(\ref{gamma})  can be expressed via the so-called spectral weight function \cite{Morozov2012},
\bea\label{J(w)}
J(\omega)=4 \sum_k |g_k|^2\delta(\omega-\omega_k),
\eea
simply as
\bea\label{cont-limit}
4 \sum_k |g_k|^2 f(\omega_k)=\int_0^{\infty} J(\omega) f(\omega) \rd\omega.
\eea
Usually, the spectral weight function is taken in the form \cite{Morozov2012,myPRA2015,myPRA2025,overcomplete,Luczka,BP-Book,Leggett}
\begin{equation}
	\label{spectral}
	J(\omega)=\lambda\,\omega_c^{1-s}\omega^s \re^{-\omega/\omega_c}.
\end{equation}
Here, $\lambda\sim |g_k|^2$ is a dimensionless coupling
constant; $s$ denotes the ohmicity index, and $\omega_c$ means
a ``cut-off'' frequency. In other words, the constant $\lambda$
defines the interaction strength; the index $s$ determines the nature
of interaction, ($0 < s < 1$ corresponds to the sub-ohmic
case, $s = 1$ corresponds to the ohmic coupling regime, and $s > 1$  corresponds to the
super-ohmic cases), while $\omega_c$ defines the shape of $J(\omega)$ at large frequencies and ensures the finiteness of all the
frequency moments. The spectral weight function can also be
modified, for example, by introducing the logarithmic perturbations of the
power-law profiles~\cite{giraldi2017}. Note that from the viewpoint of stochastic processes, the case $s=1$ corresponds to a white noise, whereas the ohmicity index $s=0$ (sometimes such a nature of interaction is also considered) is related to a flicker-noise~\cite{YLK}.

\section{Dynamics of negativity }\label{sec3}

Expression (\ref{rhoS(t)}) for the reduced density matrix is valid in the general case of a $N$-spin system. At $N=2$, the reduced density matrix takes the form
\begin{equation}\label{rhoS1}
	\varrho_S(t)=
	\begin{pmatrix}
		|a|^2 & a b^* \re^{-\ri\omega_0 t-\gamma(t)-\ri\Delta(t)} & a c^* \re^{-\ri\omega_0 t-\gamma(t)-\ri\Delta(t)} & a d^* \re^{-4\gamma(t)-2\ri\omega_0t} \\
		a^* b \re^{\ri\omega_0 t-\gamma(t)+\ri\Delta(t)} & |b|^2 & b c^* & b d^* \re^{-\ri\omega_0 t-\gamma(t)+\ri\Delta(t)} \\
		a^* c \re^{\ri\omega_0 t-\gamma(t)+\ri\Delta(t)} & b^* c & |c|^2 & c d^* \re^{-\ri\omega_0 t-\gamma(t)+\ri\Delta(t)} \\
		a^* d \re^{-4\gamma(t)+2\ri\omega_0t} & b^* d \re^{\ri\omega_0 t-\gamma(t)-\ri\Delta(t)} & c^* d \re^{\ri\omega_0 t-\gamma(t)-\ri\Delta(t)} & |d|^2
	\end{pmatrix}.
\end{equation}
At the initial time $t=0$, it consists only of the products of amplitudes $a$, $b$, $c$, $d$ and their conjugate counterparts, and describes the pure state of the system (regardless of whether two spins are entangled or not). The system state is getting mixed with time, and its purity ${\cal P}= \mbox{Tr}_S[\varrho_S(t)]^2$ becomes less than one, ${\cal P}<1$. It is worth emphasizing that the purity does not contain the frequency $\omega_0$ or the phase shift $\Delta(t)$, which are present in the off-diagonal elements of the reduced density matrix.

On the other hand, there are two basic characteristics, which describe the measure of system separability or its entanglement. In this section, we analyze the first of the above mentioned measures using the Peres-Horodecki criterion \cite{Ban2010}.

A mixed state, described by the density matrix $\varrho$ acting in the Hilbert space $\mathcal{H}_A\otimes \mathcal{H}_B$ of two subsystems, is separable if there exist the probabilities $p_n>0$ and density matrices $\varrho_A^n$, $\varrho_B^n$, which correspond to two mixed states defined in the subspaces $\mathcal{H}_A$ and $\mathcal{H}_B$ , for which the following symbolic relation is valid:
\bea\label{separability}
\varrho=\sum_n p_n \varrho_A^n \varrho_B^n.
\eea
It could be assumed without the loss of generality in the above expression that 
$\varrho_A^n$ and $\varrho_B^n$
are all rank-1 projections, that is, they represent pure ensembles of the appropriate subsystems. 
If equation~(\ref{separability}) is satisfied, then we can interpret the total state as a probability distribution over uncorrelated product states. In case this relation is violated, the two mixed states are positioned as the non-separable states. 

One of the basic characteristics, which allows one to introduce a quantitative measure of non-separability the states, is the so-called negativity \cite{Ban2010}. This quantity is based on the Peres--Horodecki (PH) separability criterion%
\footnote{Other separability criteria include the range criterion, reduction criterion, and those based on uncertainty relations (see, e.g.,~\cite{PhysRep2009} for a review of separability criteria in discrete variable systems).}
, also known as the positive partial transpose (PPT) criterion~\cite{Peres1996,Horodecki1996,Zyczkowski1998}. The PH criterion is applicable for a low dimension case of the $2\times 2$ Hilbert space studied in the present article. 
According to this criterion, a necessary condition for a bipartite density matrix $\varrho$ describing subsystems $A$ and $B$ to be separable is that all eigenvalues of the partially transposed density matrix are non-negative.

Let us consider a generalization of the density matrix $\varrho$ of the composite quantum system [c.f. equation~(\ref{separability})], acting in the Hilbert space $\mathcal{H}_A \otimes \mathcal{H}_B$:
\begin{equation}\label{rhoAB-general}
	\varrho_S =
	\sum_{ijkl}
	\varrho_{kl}^{ij}
	|i\rangle\langle j|
	\otimes
	|k\rangle\langle l|,
\end{equation}
where the tensor elements $\varrho_{kl}^{ij}$ define a coupling (to be more specific --- an entanglement) of the quantum states in the composite Hilbert space. The next step on the route of  application of the PH criterion is to introduce the operation of partial transposition, which acts only on one of the subsystems. In the present work, the transposition is performed with respect to subsystem $B$. The partially transposed density matrix is therefore defined as
\begin{equation}
	\varrho^{T_B}_S\label{BT-transposition}
	=
	(I \otimes T)(\varrho_S),
\end{equation}
where $I$ denotes the identity operator acting on subsystem $A$, while $T$ represents the transposition operation acting exclusively on subsystem $B$. { Applying the transposition to the density operator leads to
\begin{equation}\label{rhoTB}
	\varrho^{T_B}_S
	=
	\sum_{ijkl}
	\varrho_{kl}^{ij}
	|i\rangle\langle j|
	\otimes
	(|k\rangle\langle l|)^{\dagger}
	=
	\sum_{ijkl}
	\varrho_{kl}^{ij}
	|i\rangle\langle j|
	\otimes
	|l\rangle\langle k|
	=
	\sum_{ijkl}
	\varrho_{lk}^{ij}
	|i\rangle\langle j|
	\otimes
	|k\rangle\langle l|.
\end{equation}}
The PH criterion states that if the quantum state is separable, all eigenvalues of the partially transposed density matrix $\varrho^{T_B}_S$ must be non-negative. 
Conversely, the appearance of at least one negative eigenvalue indicates the existence of entanglement in the bipartite system.

Once the partially transposed density matrix $\varrho^{T_B}_S$ is constructed, the negativity can be evaluated as
\begin{equation}
	\mathcal{N}(\varrho^{T_B}_S)
	=
	\sum_{\lambda_i < 0}
	|\lambda_i|,
\end{equation}
where the summation is performed over all negative eigenvalues of the $\varrho^{T_B}_S$. Larger values of the negativity correspond to stronger quantum entanglement, whereas vanishing negativity indicates a separable quantum state, in agreement with the PPT criterion.

Under the operation of partial transposition (\ref{BT-transposition}), the two-spin reduced density matrix (\ref{rhoS1}) converts to 
\begin{equation}\label{rhoS1TB}
\varrho_S^{T_B}(t)=
\begin{pmatrix}
	|a|^2 & a^* b \re^{\ri\omega_0 t-\gamma(t)+\ri\Delta(t)}& a c^* \re^{-\ri\omega_0 t-\gamma(t)-\ri\Delta(t)} &b c^*  \\
	a b^* \re^{-\ri\omega_0 t-\gamma(t)-\ri\Delta(t)} & |b|^2 & a d^* \re^{-4\gamma(t)-2\ri\omega_0t}& b d^* \re^{-\ri\omega_0 t-\gamma(t)+\ri\Delta(t)} \\
	a^* c \re^{\ri\omega_0 t-\gamma(t)+\ri\Delta(t)} &a^* d \re^{-4\gamma(t)+2\ri\omega_0t}  & |c|^2 & c^* d \re^{\ri\omega_0 t-\gamma(t)-\ri\Delta(t)}  \\
	 b^* c  & b^* d \re^{\ri\omega_0 t-\gamma(t)-\ri\Delta(t)} & c d^* \re^{-\ri\omega_0 t-\gamma(t)+\ri\Delta(t)} & |d|^2
\end{pmatrix}.
\end{equation}
Thus, calculation of the negativity implies a solution of the eigenvalue problem, which in the general case of the matrix (\ref{rhoS1TB}) could be performed only numerically.
However, in some particular cases one can derive analytical expressions for $\mathcal{N}(\varrho^{T_B}_S)$. 

The simplest result can be obtained when we consider the system evolution at very large times. It is well-known \cite{Morozov2012} that at the ohmicity regimes with $s<2$, the generalized decoherence function (\ref{gamma}) tends to infinity, $\lim_{t\to\infty}\gamma(t)=\infty$. In such a case, all the exponents in the two-spin reduced density matrix (\ref{rhoS1}) are equal to zero, and the only non-vanishing values are the diagonal elements and a pair of the off-diagonal elements:
\begin{equation}\label{rhoSinfty}
	\varrho_S(t\to\infty)=
	\begin{pmatrix}
		|a|^2 & 0 & 0 & 0 \\
		0 & |b|^2 & b c^* &0 \\
		0 & b^* c & |c|^2 & 0 \\
		0 & 0 & 0 & |d|^2
	\end{pmatrix}.
\end{equation}
The eigenvalues of the corresponding partially transposed matrix
\begin{equation}\label{rhoS1TBinfty}
	\varrho_S^{T_B}(t\to\infty)=
	\begin{pmatrix}
		|a|^2 & 0 & 0 & b c^* \\
		0 & |b|^2 &0 &0 \\
		0 & 0 & |c|^2 & 0 \\
		b^* c & 0 & 0 & |d|^2
	\end{pmatrix}
\end{equation}
can be found explicitly. A straightforward analysis shows that there exists an eigenvalue {
\bea\label{Ntinfty}
&&\lambda_1=\frac{|a|^2+|d|^2-\sqrt{\left(|a|^2-|d|^2\right)^2+4 |b|^2 |c|^2}}{2}, 
\eea
which can be easily shown to be  negative if}
\bea\label{Ntinfty1}
|a||d|<|b||c|.
\eea
The absolute value of (\ref{Ntinfty}) defines the system negativity, $|\lambda_1|\equiv{\cal N}$. In section~\ref{sec3}, the obtained result (\ref{Ntinfty})--(\ref{Ntinfty1}) is compared with the expression for quantum concurrence derived within the Wootters' criterion \cite{Wootters1998}.

\section{Dynamics of the concurrence} \label{sec4}

Although an evaluation of the entanglement measures generally involves complicated optimization procedures, a much simpler method exists for arbitrary two-qubit states~\cite{Hill1997}. This formulation is based on the so-called spin-flip transformation, which plays a central role in the definition of the concurrence introduced by Wootters~\cite{Sakurai2007}. To a certain degree, this definition is related to a notion of the ``mean'' value of concurrences of the pure states, which compose the mixed state of the bipartite system%
\footnote{It is shown in the paper by Wootters~\cite{Wootters1998} that an average value of the so-called preconcurrence can be attributed to the definition~(\ref{concurr}) of quantum concurrence, which displays the system entanglement most comprehensively.}.  

For a general two-qubit density matrix $\varrho_S$, the concurrence is defined via the eigenvalues of the matrix
\begin{equation}\label{R}
	R =
	\sqrt{
		\sqrt{\varrho_S}\,
		\widetilde{\varrho}_S\,
		\sqrt{\varrho_S}
	},
\end{equation}
where
\bea\label{Rtilde}
&&	\widetilde{\varrho}_S=
\sigma_y^{(1)} \sigma_y^{(2)}	\varrho^{*}_S \,\sigma_y^{(1)} \sigma_y^{(2)},
\\
\nonumber
&&\sigma_y^{(1)}=\sigma_y\otimes {\cal I},\qquad \sigma_y^{(2)}= {\cal I}\otimes\sigma_y
\eea
is the spin-flipped density matrix defined by the one-qubit Pauli matrices $\sigma_y$ and the complex conjugate two-spin density matrix $\varrho_S^*$.
 In case the eigenvalues of $R$, arranged in decreasing order, are denoted as $\lambda_1,\lambda_2,\lambda_3,\lambda_4$, the concurrence is given by
\begin{equation}\label{concurr}
	\mathcal{C}(\varrho)
	=
	\max
	\left(
	0,
	\lambda_1-\lambda_2-\lambda_3-\lambda_4
	\right).
\end{equation}
The concurrence varies from $0$ for separable states to $1$ for maximally entangled states and therefore provides a convenient quantitative measure of bipartite entanglement in two-qubit systems.

It is much more convenient for practical purposes \cite{Wootters1998} to treat the $\lambda_i$ as the positive square roots
of the eigenvalues of the non-Hermitian matrix
\begin{equation}\label{calR}
	\mathcal{R}=\varrho_S\widetilde{\varrho}_S,
\end{equation}
where we omit the time dependence of the matrices for brevity.

Let us calculate how the system concurrence at the initial time $t=0$ differs from its asymptotic value at $t\to\infty$. Like in section~\ref{sec2}, we allow the ohmicity indexes to be in the interval $0<s<2$. Since the initial state of the bipartite system is taken to be pure at $t=0$ [see equation~(\ref{rhoS1})], its quantum concurrence is defined in a usual manner \cite{Tkachuk},
\bea\label{concurr-0}
\mathcal{C}(t=0)\equiv \mathcal{C}_0=2 |a d- b c|.
\eea
A straightforward calculation of the eigenvalues of matrix \eqref{calR} at $t\to\infty$ yields the following $\lambda_i$:
\bea\label{lambda-infty}
\lambda_1=0, \qquad\lambda_2= 2 |b| |c|, \qquad\lambda_3=\lambda_4=|a||d|.
\eea
To calculate the bipartite system concurrence, one has to consider three possible relations between the amplitudes $a$, $b$, $c$ and $d$:
\bea\label{ent}
	&&\mbox{if}\,\, \lambda_2>2 \lambda_{3,4},\quad\mbox{then}\,\,  \mathcal{C}_{\infty}=\mbox{max}\left\{0,2\left( |b||c|-|a||d|\right)\right\}>0,\,\, \mbox{\textit{the state is entangled}};
\eea
\bea\label{disent}
\nonumber
&&\mbox{if}\,\,\lambda_{3,4}\!<\lambda_2<\!2 \lambda_{3,4}, \mbox{then}\,\, \mathcal{C}_{\infty}=\mbox{max}\left\{0,2\left( |b||c|-|a||d|\right)\right\}=0,\,\,
\mbox{\textit{the state is disentangled}},\\
&&	\mbox{if}\,\, \lambda_{3,4}>\lambda_2, \qquad\quad\mbox{then}\,\, \mathcal{C}_{\infty}=\mbox{max}\left\{0,-2 |b||c|\right\}=0,\qquad\qquad\mbox{\textit{the state is disentangled}}.
\eea
In (\ref{ent})--(\ref{disent}) we denote $\mathcal{C}_{\infty}\equiv \mathcal{C}(t\to\infty)$.

Having defined $a=|a| \re^{\ri\phi_a}$, $b=|b| \re^{\ri\phi_b}$,  $c=|c| \re^{\ri\phi_c}$, $d=|d| \re^{\ri\phi_d}$, it is easy to verify that the initial concurrence (\ref{concurr-0}) depends on the phase factor $\Delta\phi$,
\bea\label{concurr-0-phi}
&& \mathcal{C}_0=2 \sqrt{|a|^2 |d|^2+|b|^2 |c|^2-2 |a||b||c||d| \cos\Delta\phi},\\
	\nonumber &&\Delta\phi=\phi_a+\phi_b-\phi_c-\phi_d,
\eea
and ranges from $\mathcal{C}_0=\mathcal{C}_{\infty}$ at $\Delta\phi=0$, through $\mathcal{C}_0=\mathcal{C}_{\infty}\sqrt{1+{8|a||b||c||d|}/{C^2_{\infty}}}$ at $\Delta\phi=\piup/2$ up to $\mathcal{C}_0=C_{\infty}\sqrt{1+{16 |a||b||c||d|}/{\mathcal{C}^2_{\infty}}}$ at $\Delta\phi=\piup$. In all the cases analyzed, the initial concurrence is not smaller than its long-time asymptotic value. It proves that the concurrence decreases at the final stage of the system evolution in all cases with $\Delta\phi\ne 0$ if the initial state is taken to be a (arbitrary) pure state, and the spin-bath coupling regime with $0<s<2$ is considered.

Another interesting observation can be made if one compares the negativity condition (\ref{Ntinfty1}) with that of the concurrence (\ref{ent}). It can be proven by a simple algebra that both results are consistent with each other. Namely, the bipartite state is entangled, if the reduced density matrix is non-separable. This result is quite expected since it is a manifestation of more general correspondence between the Peres-Horodetcki and Wootters' criteria \cite{Ban2010} applied to the simple dephasing model (\ref{H}).

A close relationship between both the above mentioned criteria can be also viewed as follows: if we compute the time evolution of the negativity and that of the concurrence and compare the obtained results, we will see that the corresponding ${\cal N}(t)$- and  $\mathcal{C}(t)$-curves should intersect at the abscissa axis $t$. It means that the negativity and concurrence attain non-zero values simultaneously since both criteria are related to the same physical phenomenon: an entanglement of the bipartite system. On the other hand, if one considers these characteristics mainly from the quantitative point of view, a natural expectation appears that $\mathcal{C}(t)$ and ${\cal N}(t)$ are scaled to each other by some factor, which depends on the initial state of the system. 
In Appendix~\ref{app:A}, we show that this factor equals two if one chooses the initial density matrix $\varrho_S(0)=|+,+\rangle\langle +,+|$, where $|+\rangle$ denotes the eigenstate of the 1st Pauli matrix, $\sigma_x|+\rangle=|+\rangle$. At such a choice, all elements of the initial density matrix $\varrho_S(0)$ are equal to 1/4, which considerably simplifies the subsequent calculation and allows us to obtain an exact value of this scaling factor. 

In the case of an arbitrary initial pure state, one cannot obtain the explicit value of the above mentioned scaling factor. However, the numerical estimations show that even then the $\mathcal{N}(t)$- and $\mathcal{C}(t)$-curves are not only intersecting at the abscissa axis $t$, but also their maxima are located at the same time instants.

At the end of this section we would like to draw an attention to the result (\ref{lambda-calR}) for the eigenvalues of the auxiliary matrix (\ref{calR}). Equality $\lambda_1=0$ means that a determinant of the matrix $\mathcal{R}(t)$ is also equal to zero. In its turn, taking into account the definition of the spin-flipped density matrix (\ref{Rtilde}), we conclude that a determinant of the reduced density matrix $\varrho_S(t)$ equals zero as well. Thus, the density matrix rank evolves from \textit{one} at $t=0$ (since at the initial instant of time the system is prepared in the pure state \cite{Nielsen2010}) up to \textit{three} at $t\ne 0$ (when the system is set up in the mixed state). The reduced density matrix (\ref{rhoS1}) never attains the rank \textit{four} since there always  exist [even at $t\to\infty$, see equation~(\ref{rhoSinfty})] the non-zero off-diagonal elements $b c^*$ and $b^* c$.
Note that this result is not related to the incomplete (partial) decoherence~\cite{Morozov2012}, since it occurs in the advanced super-ohmic regime with $s>2$. This is just a consequence of the degenerate structure of quantum states of the total spin operator $J_z$, see (\ref{ev-ev}). According to the definition of the reduced density matrix~(\ref{rhoS(t)}), it leads to the appearance of  non-zero off-diagonal elements, which do not depend on  $t$ at any time.

In the next section, we consider the case when the system is prepared in the mixed state at $t=0$ due to the non-selective measurement of a special kind \cite{myPRA2015,myPRA2025}. The system remains in the mixed state throughout all the evolution time despite its partial purification at the initial stage, hence the rank of the reduced density matrix is always equal to \textit{four}.

\section{Two-spin dephasing model with initial correlations}\label{sec5}

In this section, we consider in detail the dynamics of the two-qubit system, which had been initially prepared in the state different from (\ref{rho-init-noncor}). Suppose that at times $t<0$ an open system $S$ was in a thermal
equilibrium with a heat bath $B$, and at time zero one makes a
measurement on the system $S$ only. According to the general
principles of quantum measurement theory \cite{BP-Book,q-measurement}, the initial state of the composite system ($S+B$) after the measurement is described by the
density matrix
\begin{equation}
	\label{rho-SB-0}
	\varrho^{}_{SB}(0)= \sum_{m}\Omega^{}_{m}\varrho^{}_{\text{eq}}\Omega^{\dagger}_{m},
\end{equation}
where $\varrho^{}_{\text{eq}}$ means the equilibrium density matrix of the ($S+B)$-system at temperature $T$. Operators $\Omega^{}_{m}$ act in the Hilbert space of the system $S$ and correspond to possible outcomes $m$ of the measurement. For the two-spin system, the dimensionality of the Hilbert space is $N=4$; thus, the summation index $m$ runs from 1 to 4.

For the initial density matrix (\ref{rho-SB-0}) to be normalized to unity, 
\begin{equation}
	\text{Tr}\varrho^{}_{SB}(0)\!
	=\!
	\sum_{m} \text{Tr}\{\varrho^{}_{\text{eq}}\Omega^{\dagger}_{m}\Omega^{}_{m}\}=1,
\end{equation} 
where the trace is taken both over the spin and thermal bath degrees of freedom, the measurement operators $\Omega_m$ should obey the following relation:
\begin{equation}
	\label{Fm-NormCond}
	\sum_{m}\Omega^{\dagger}_{m}\Omega^{}_{m}=I,
\end{equation}
where $I$ means the identity operator. The precise form of $\Omega^{}_{m}$ is determined by the details of the measuring device \cite{BP-Book}.
In some particular cases, the measurement operators $\Omega_m$ can be defined \cite{myPRA2015,overcomplete} as 
\begin{equation}
	\label{Omega-m-gen}
	\Omega^{}_{m}=|\varphi^{}_{m}\rangle \langle \psi^{}_{m}|.
\end{equation}
From a mathematical viewpoint, $\Omega^{}_{m}$ can be treated as some kind of the ``skew-projecting'' operators defined on the pure states $|\varphi^{}_{m}\rangle $ and $|\psi_{m}\rangle$ [see also equation~(\ref{psi})].  Under more comprehensive analysis~\cite{myPRA2025}, the non-selective measurement scheme (\ref{rho-SB-0}) can be considered as a combined effect of the selective (projective) measurements, the unitary transformations, and the subsequent mixing of the obtained quantum states with the probabilities $w(m)=\text{Tr}\big\{\Omega^{\dagger}_m\Omega_m \varrho^{}_{\rm eq}\big\}$.

In~\cite{myPRA2015,myPRA2025}, a detailed study of the system dynamics initially prepared in the mixed state due to a non-selective measurement was performed using the one-spin dephasing model. A generalization to the two-qubit case is straightforward: the reduced density matrix (\ref{rhoS(t)}) should be multiplied by a time-dependent function $F_{nm}^c(t)$ \cite{Gong2013}, which takes into account the initial correlations in the bipartite system and has the following form:
\bea\label{Fmn-cor}
F_{nm}^c(t)\equiv\exp\left(-\gamma^{\rm cor}_{nm}(t)+\ri\chi_{nm}(t)\right)=\frac{
	\sum\limits_{r=1}^4\sum\limits_{l=1}^4\left(\langle l|\Omega^{\dagger}_r P_{nm}\Omega_r|l\rangle \re^{-\ri\Phi_{nm}^{(l)}(t)} \re^{-\beta\omega_0 l} \re^{\beta l^2 K}
	\right)}
	{\sum\limits_{r=1}^4\sum\limits_{l=1}^4\left(\langle l|\Omega^{\dagger}_r P_{nm}\Omega_r|l\rangle \re^{-\beta\omega_0 l} \re^{\beta l^2 K}
		\right)}.
\eea

Like in the one-spin case \cite{myPRA2015,myPRA2025}, we have separated the correlational contribution $\gamma^{\rm cor}_{mn}(t)$ to the total decoherence function and the phase shift $\chi_{mn}(t)$ due to the initial correlations induced by the non-selective measurement performed over the composite system. From the mathematical point of view, $\gamma^{\rm cor}_{mn}(t)$ and $\chi_{mn}(t)$ define  the absolute value and the phase of  $F_{mn}^c(t)$. Note that unlike (\ref{gamma}), which tends to infinity at the ohmicity indexes $0<s<2$, the correlational factor  $F_{mn}^c(t)$ is a bounded oscillating function. 

In equation~(\ref{Fmn-cor}), we denote that $P_{nm}=|n\rangle\langle m|$; $|n\rangle$ is the eigenstate of $J_z$ with the eigenvalue $n$, and the constant $K$ is defined as
\bea\label{C-cor}
K=4 \sum_k\frac{ |g_k|^2}{\omega_k},
\eea 
while the time-dependent phase shift
\bea\label{Phi-l}
\Phi_{nm}^{(l)}(t)=2 (n-m) l\Phi(t)
\eea
 deals with the state eigenvalues $m$, $n$, $l$ and the function $\Phi(t)$ defined as follows:
\bea\label{Phi}
\Phi(t)=4 \sum_k |g_k|^2
\frac{\sin(\omega_k t)}{\omega^2_k}.
\eea
The functions (\ref{C-cor})--(\ref{Phi}) can be calculated analytically using the expression (\ref{spectral}) for the spectral weight function (\ref{J(w)}). It is worthwhile to note that (\ref{Phi}) resembles expression (\ref{Delta}) for the phase shift dealing with the indirect bath induced spin-spin interaction, and the latter  can now be rewritten as 
{
\bea\label{Delta1}\Delta(t)=\Phi(t)-K t.
\eea

Since the values (\ref{C-cor}) and (\ref{Phi})--(\ref{Delta1}) are fundamental for a description of the initial condition and reduced dynamics of the two-spin system, it is instructive to analyse their limits and, consequently, their contribution to time behaviour of the reduced density matrix. The renormalization constant $K$ is proportional to the Gamma-function $\Gamma(s)$ and tends to infinity in the advanced sub-ohmic ($s\ll 1$) and super-ohmic ($s\gg 1$) regimes. The dynamic function~(\ref{Phi}) behaves at the long-time limit as $\lim_{t\to\infty} \Phi(t)=\frac{\piup}{2}\lim_{\omega\to 0}\frac{J(\omega)}{\omega}$ \cite{Morozov2012}, and, therefore, diverges at the sub-ohmic regime while is vanishing at the super-ohmic coupling and tends to a constant value at $s=1$. In all the cases discussed, the leading term in equation~(\ref{Delta1}) is $Kt$, and the phase shift $\Delta(t)$ diverges linearly with time at $t\to\infty$. Nevertheless, the eventual fast oscillations, which can be generated by the phase functions $\Phi(t)$ and $\Delta(t)$, are not observed since they are completely damped at long times due to the action of the decoherence function~(\ref{gamma}). Some remnants of the above oscillatory behaviour could exist only at the advanced super-ohmic regime with $s\gg 1$.
}

In its turn, the initial value of the reduced density matrix $[\varrho_S(0)]_{mn}$ is now modified (as compared to the pure states studied in previous sections) and reads as
\bea\label{rho(0)}
\left[\varrho_S(0)\right]_{mn}=\frac{
	\sum\limits_{r=1}^4\sum\limits_{l=1}^4\left(\langle l|\Omega^{\dagger}_r P_{nm}\Omega_r|l\rangle \re^{-\beta\omega_0 l} \re^{\beta l^2 K}
	\right)}
{\sum\limits_{r=1}^4\sum\limits_{l=1}^4\left(\langle l|\Omega^{\dagger}_r \Omega_r|l\rangle \re^{-\beta\omega_0 l} \re^{\beta l^2 K}
	\right)}.
	\eea

In the general case \cite{giraldi2021,giraldi2022short}, the correlational factor (\ref{Fmn-cor}) describes both the decoherence processes (when $|F_{mn}^c(t)|<1$) and the coherence enhancement (when $|F_{mn}^c(t)|>1$). The matter of fact is that the correlational contribution to the generalized decoherence function $\gamma_{nm}^{\rm cor}(t)$ is a non-linear function in interaction strength [see equation~(\ref{gam_cor})], while the sum of the vacuum and thermal contributions (\ref{gamma}) is of the first order in $\lambda\sim|g_k|^2$. Therefore, at the initial stage of the system evolution and at sufficiently large coupling constants, the recoherence/decoherence events persist until the vacuum and
thermal fluctuations of the bath start to dominate, leading to a permanent coherence loss and diminishing all the contribution dealing with the initial system preparation \cite{YLK}. 

It should be emphasised that the correlational contribution to the generalized decoherence function of the two-spin system has a much more complicated structure (\ref{Fmn-cor}) in comparison with the single-qubit case~\cite{myPRA2015}. Nevertheless, one can perform the non-selective measurement of a special kind, which ensures a permanent coherence growth at the initial stage of the system evolution. Like in the one-spin case~\cite{myPRA2015,myPRA2025}, a necessary condition of such a system behaviour can be presented as
\begin{equation}
	\label{Gram}
	G= \sum_{m}\Omega^{}_{m}\Omega^{\dagger}_{m}=\mbox{diag}\,.
\end{equation}
It means that the Gram operator $G$ constructed on the measurement state vectors $|\varphi_m\rangle$ has a diagonal structure. However, for the two-qubit system, this condition should be supplemented by some additional requirements imposed on the subset $|\varphi_m\rangle$, which are described in detail in the Appendix~\ref{app:B}.

As a result, the correlational part of the decoherence function $\gamma_{mn}^{\rm cor}(t)$ becomes of the following form:
\begin{equation}
	\label{gam_cor}
	\gamma_{nm}^{\rm cor}(t)=
	-\frac{1}{2}\ln\left[1+\frac{\sin^2[2(n-m)\Phi(t)]}{\sinh^2(\beta\omega_0)} \right],
\end{equation}
and the related phase shift $\chi_{nm}(t)$ can be presented as
\begin{equation}
	\label{chi_cor}
\chi_{nm}(t)=-\arctan\Big\{\coth(\beta\omega_0)\tan[2 (n-m)\Phi(t)]
\Big\}.
\end{equation}
It is seen from (\ref{gam_cor}) that the correlational part of the decoherence function is non-positive at all times, $\gamma_{mn}^{\rm cor}(t)\leqslant 0$. In case we define the total generalized decoherence function \cite{myPRA2025} as
\bea\label{gam_total}
\gamma_{nm}^{\rm tot}=\gamma(t)(n-m)^2+\gamma_{nm}^{\rm cor}(t),
\eea
see also Eqs.~(\ref{rhoS(t)}) and (\ref{Fmn-cor}), its absolute value divided by $t$ can be considered as a coherence increment (if $\gamma_{nm}^{\rm tot}(t)<0$) or decrement (if $\gamma_{nm}^{\rm tot}(t)>0$).

As soon as we define all the elements of the reduced density matrix obtained after the non-selective measurement of the special kind,
\bea\label{rhoS(t)-tot}
[\varrho_S^{\rm tot}(t)]_{mn}=[\varrho_S(t)]_{mn} F_{mn}^c(t),
\eea
we are in a  position to study the dynamics of the system purity ${\cal P}(t)=\mbox{Tr}_S [\varrho^{\rm tot}_S(t)]^2$ and compare it with the dynamics of the concurrence $\mathcal{C}(t)$. It should be stressed that the system purity does not contain the trigonometric functions dealing with the phase factors $\Delta(t)$ and $\chi_{nm}(t)$, and its time behaviour is determined only by that of the total generalized decoherence function. Quite contrary, the time evolution of the concurrence is determined by the eigenvalues of the auxiliary density matrix (\ref{calR}), which possesses more ``refined'' information contained in various trigonometric functions of the phase shifts $\Delta(t)$ and $\chi_{nm}(t)$.	Obviously, unlike in the case of initial pure states considered in section~\ref{sec4}, the rank of the density matrix (\ref{rhoS(t)-tot}) is equal to \textit{four} at all times, thus yielding only non-zero eigenvalues of the auxiliary matrix~(\ref{calR}).

\section{Conclusions and outlook}

In this paper, we consider two different but interrelated approaches aimed at the research of entanglement in the two-spin system surrounded by the bosonic environment. This study is performed for the dephasing model, which allows us to obtain exact results at different initial state preparations. 

We study in detail the dynamics of negativity $\mathcal{N}(t)$, which is known to be a quantitative measure that characterises the system non-separability; in the case of a two-spin system it can be computed on the basis of the PH criterium. Similar calculations have been performed to obtain the quantum concurrence $\mathcal{C}(t)$ using the Wootters' criterium. Both criteria are known to be connected to each other \cite{Ban2010}. In the case when the system had been initially prepared in the pure state $|+,+\rangle\langle+,+|$, we obtained the scaling factor relating $\mathcal{C}(t)$ and $\mathcal{N}(t)$, which turned out to be equal to two.

Though in the general case of an arbitrary initial pure state one cannot obtain analytic formulas relating the negativity and concurrence, we derived this relation in the long time limit $t\to\infty$. When the ohmicity indexes are bounded in the interval $0<s<2$, there appears a total decoherence of the bipartite system, and the only non-zero elements of the reduced density matrix (except its diagonal components) are those related to the multiple eigenvalues $m_{2,3}=0$ of the total spin operator  $J_z$. This simplification allows us to obtain the analytical expressions for the system negativity and concurrence, which, quite expectedly, are closely interrelated in a complete correspondence with the results obtained in \cite{Ban2010}. It has been also noted that
during entire system evolution, the rank of the reduced density matrix equals three and does not reach the maximum value (four), even though the system becomes mixed at $t\ne 0$.

A spin-boson interaction almost always leads to a permanent coherence loss%
\footnote{The cases of the advanced sub-ohmic ($s\ll 1$) and super-ohmic ($s\gg 2$) coupling regimes, when the recoherence/decoherence processes emerge due to a specific nature of the spin-boson interaction, seem to be less interesting from the viewpoint of entanglement studies, though the main tendencies of the $\mathcal{C}(t)$ dynamics were caught \cite{entang} at various ohmicity indexes beyond these extreme values.}.
However, if the system is prepared initially in the mixed state due to the non-selective measurement, and the spin-bath coupling is strong enough, the recoherence/decoherence processes can be observed { under general conditions or for the ohmic-like forms of spectral densities \cite{giraldi2021}. Mainly, the enhancement of the system coherence occurs at small and intermediate times of the system evolution \cite{giraldi2022short}.}


Moreover, using the special kind of the above mentioned measurements, when the Gram operator constructed on one subset of the state vectors is diagonal, one can ensure a permanent coherence enhancement at short times. We have generalized this result, known earlier for the one-qubit systems~\cite{myPRA2015,myPRA2025}, for a more topical bipartite case. 
Thus, an intriguing problem arises to investigate interrelations between the dynamics of the system purity and the dynamics of the concurrence at the initial stage of the system evolution. 

There is a common viewpoint \cite{ficel2015} that an increase of the system-environment correlations of the quantum nature favours the entanglement (using an example of the cavity modes interacting with the squeezed reservoir). It would be interesting to find additional evidence supporting or questioning this statement for the case of the correlated thermal bath interacting with two spins. The claims made in \cite{ficel2015} that the initial coherence can outlive the initial entanglement, or that the revival of entanglement occurs even after the decoherence, should be verified also for other open quantum systems. In the present case, we encountered similar initial spin-environment correlations arising due to the non-selective quantum measurement, which are responsible for the setup of recoherence/decoherence events, and, probably, for the enhancement of the qubits entanglement at short or even at intermediate times.

Since there are plenty of parameters related to the initial state preparation (as it is emphasized in Appendix~\ref{app:B}), we believe it is possible to maximally merge the periods of the highest purity with those of the highest concurrence. Obviously, this expectation can be verified only by performing extended numerical calculations, which we plan to do in the forthcoming paper.

\section*{Acknowledgement}

These studies are supported by Project FF-28F (No. 0126U002265) from the Ministry of Education and Science of Ukraine.
One of the authors (V.~I.) is cordially grateful to Professor Mykhailo Tokarchuk, who once had suggested him to pay a close attention to the problems of quantum kinetics and the theory of open quantum systems that was permanently followed by the interest in this work, encouragement and stimulating discussions.

\appendix

\section{Relation between the negativity and concurrence at the special kind of initial pure state preparation}
\label{app:A}
\renewcommand{\theequation}{A.\arabic{equation}}

Since the eigenvalue calculation in the problems dealing with the system entanglement \cite{Hill1997,Wootters1998} is very sensitive to the coefficients of the reduced density matrix, and it is essential for the initial two-qubit state not to be a part of a decoherence-free subspace, it is quite natural to choose the initial state as $\varrho_S(0)=|+,+\rangle\langle +,+|$, where $|+\rangle$ denotes the eigenstate of the 1st Pauli matrix, $\sigma_x|+\rangle=|+\rangle$. Such a choice is believed to be optimal if, for instance, one focuses solely on the study of the bath influence on the qubits entanglement \cite{entang}.  
In such a case, all the amplitudes characterizing the initial pure state are equal to each other, $a=b=c=d=1/2$, and the time-dependent reduced density matrix reads as
\begin{equation}\label{rhoS++}
	\varrho_S(t)=\frac{1}{4}
	\begin{pmatrix}
		1 &  \re^{-\ri\omega_0 t-\gamma(t)-\ri\Delta(t)} &  \re^{-\ri\omega_0 t-\gamma(t)-\ri\Delta(t)} &  \re^{-4\gamma(t)-2\ri\omega_0t} \\
		\re^{\ri\omega_0 t-\gamma(t)+\ri\Delta(t)} & 1 & 1& \re^{-\ri\omega_0 t-\gamma(t)+\ri\Delta(t)} \\
		\re^{\ri\omega_0 t-\gamma(t)+\ri\Delta(t)} & 1 & 1 & \re^{-\ri\omega_0 t-\gamma(t)+\ri\Delta(t)} \\
		\re^{-4\gamma(t)+2\ri\omega_0t} &\re^{\ri\omega_0 t-\gamma(t)-\ri\Delta(t)} &  \re^{\ri\omega_0 t-\gamma(t)-\ri\Delta(t)} &1
	\end{pmatrix}.
\end{equation}
For this state, the negativity has been already obtained \cite{Smetana} in the form 
\begin{equation}\label{negativity_final}
	\mathcal{N}(t)
	=
	\frac18
	\sqrt{
		\left(1-\re^{-4\gamma(t)}\right)^2
		+
		16\re^{-2\gamma(t)}
		\sin^2\!\Delta(t)
	}
	-
	\frac18
	\left(
	1-\re^{-4\gamma(t)}
	\right).
\end{equation}

Using the explicit form of the reduced density matrix (\ref{rhoS++}), it is straightforward to derive the spin-flipped density matrix (\ref{Rtilde}) and, at the next stage, to compute the matrix (\ref{calR}).
If \(\mu_i\) are the eigenvalues of \(\mathcal{R}(t)\), then the quantities entering the Wootters' formula are $\lambda_i=\sqrt{\mu_i}$.
For the auxiliary matrix (\ref{calR}), these quantities look as follows:
\begin{equation}
	\lambda_1=0,
	\quad
	\lambda_2=\frac14\left(1-\re^{-4\gamma(t)}\right),
	\quad 
	\lambda_3=
	\sqrt{
		\frac{
			A+B+\sqrt{A(A+2B)}
		}{32}
	},
	\quad
	\lambda_4=
	\sqrt{
		\frac{
			A+B-\sqrt{A(A+2B)}
		}{32}.
	}
	\label{lambda-calR}
\end{equation}
Here, for compactness, we introduced
\bea\label{A-B}
	A=
	\left(1-\re^{-4\gamma(t)}\right)^2
	+
	16\re^{-2\gamma(t)}\sin^2\Delta(t),\qquad
	B=
	4\left(1-\re^{-2\gamma(t)}\right)^2 .
	\label{B_definition}
\eea

The difference between the two quantities \(\lambda_3\) and \(\lambda_4\) can be simplified using the identity $(\lambda_3-\lambda_4)^2
=
\lambda_3^2+\lambda_4^2-2\lambda_3\lambda_4$ and noting that according to equation~(\ref{lambda-calR}) the sum of its squares reads as
\begin{equation}\label{sum-lambda34}
	\lambda_3^2+\lambda_4^2
	=
	\frac{A+B}{16},
\end{equation}
while the product is
\begin{equation}\label{prod-lambda34}
	\lambda_3\lambda_4
	=
	\sqrt{
		\frac{
			\left(A+B+\sqrt{A(A+2B)}\right)
			\left(A+B-\sqrt{A(A+2B)}\right)
		}{32^2}
	}=\frac{B}{32}
	\end{equation}
since \(B\geqslant 0\). Hence,
\begin{equation}
	(\lambda_3-\lambda_4)
	=\sqrt{
	\frac{A+B}{16}
	-
	2\frac{B}{32}}
	=\frac14\sqrt{A}.
	\end{equation}
Returning to the explicit form of \(A\), we find
\begin{equation}
	\lambda_3-\lambda_4
	=
	\frac14
	\sqrt{
		\left(1-\re^{-4\gamma(t)}\right)^2
		+
		16\re^{-2\gamma(t)}\sin^2\Delta(t)
	}.
	\label{lambda_difference}
\end{equation}
The Wootters' concurrence is defined by arranging the quantities \(\lambda_i\) in decreasing order and evaluating
\begin{equation}
	\mathcal{C}(t)=
	\max\left\{
	0,\lambda_3-\lambda_4-\lambda_2-\lambda_1
	\right\}.
\end{equation}
Taking into account $\lambda_1$ and $\lambda_2$ from (\ref{lambda-calR}), and equation~(\ref{lambda_difference}), we obtain
\begin{equation}
	\mathcal{C}(t)=
	\frac14
	\sqrt{
		\left(1-\re^{-4\gamma(t)}\right)^2
		+
		16\re^{-2\gamma(t)}\sin^2\Delta(t)
	}
	-
	\frac14
	\left(1-\re^{-16\gamma(t)}\right).
	\label{concurrence_final}
\end{equation}
Thus, a simple comparison with equation~\eqref{negativity_final} shows that for the considered two-spin state, the Wootters' concurrence is directly proportional to the negativity:
\begin{equation}
		\mathcal{C}(t)=2\mathcal{N}(t).
\end{equation}
Therefore, for this particular dynamic state, both measures contain the same information about bipartite entanglement. 

%

\section{Reduction of the correlational contribution to a single-spin case at the special kind of non-selective measurement
}
\label{app:B}
\renewcommand{\theequation}{B.\arabic{equation}}
\setcounter{equation}{0}

A subject of our interest is the factor (\ref{Fmn-cor}), which defines the correlational contribution $\gamma^{\rm cor}_{nm}(t)$ to the total decoherence function \eqref{gam_total} and the phase shift $\chi_{nm}(t)$. First of all, let us note that like in the one-spin case \cite{myPRA2015}, the following identity takes place:
\bea\label{GP-zero}
\sum_{r=1}^4\sum_{l=1}^4\langle l|\Omega^{\dagger}_r P_{nm}\Omega_r|l\rangle=\mbox{Tr}_S\sum_{r=1}^4\Omega^{\dagger}_r P_{nm}\Omega_r=\mbox{Tr}_S\sum_{r=1}^4\Omega_r\Omega^{\dagger}_r  P_{nm}=\mbox{Tr}_S\, G P_{nm}=0\\
\nonumber \mbox{for}\,\,n\ne m \quad \mbox{and}\quad G=\mbox{diag}.
\eea
Hereafter, the summation runs over the computational basis (\ref{ev-ev}); we shall omit the summation limits for brevity.
To present the relation (\ref{Fmn-cor}) in more detail, we should expand the measurement vector subsets $|\psi_m\rangle$ and $|\varphi_m\rangle$ over the above mentioned computational basis as
\bea\label{psi-phi}
|\psi_r\rangle=\sum_k a_{rk}|k\rangle, \qquad |\varphi_r\rangle=\sum_k b_{rk}|k\rangle.
\eea

It follows from the normalization condition (\ref{Fm-NormCond}) that
\bea\label{norm-cond-a}
I=\sum_r\Omega^{\dagger}_r\Omega_r=\sum_r|\psi_r\rangle\langle\psi_r|=\sum_r\sum_{k k'}a_{rk}a^*_{r k'}|k\rangle\langle k'|\quad\Rightarrow\quad \sum_r a_{rk}a^*_{r k'}=\delta_{kk'},
\eea
where $\delta_{kk'}$ is the Kronecker delta-symbol.

In a similar way, taking into account 
the diagonality of the Gram operator $G$, we obtain:
\bea\label{cond-b}
G=\sum_r\Omega_r\Omega^{\dagger}_r=\sum_r|\varphi_r\rangle\langle\varphi_r|=\sum_r\sum_{k k'}b_{rk}b^*_{r k'}|k\rangle\langle k'|\quad\Rightarrow\quad \sum_r b_{rk}b^*_{r k'}=\mathcal{B}(k)\delta_{kk'},
\eea
where $\mathcal{B}(k)$ depends on the expansion coefficients (amplitudes) $b_k$. If the subset $|\varphi_m\rangle$ forms an orthonormal complete basis \cite{myPRA2015,myPRA2025}, then $\mathcal{B}(k)\equiv 1$. Otherwise, the vectors of the subset $|\varphi_m\rangle$ are not orthogonal, although normalized: 
\bea\label{norm-cond-phi}
\langle\varphi_r|\varphi_{r'}\rangle=\sum_k b_{r k} b^*_{r' k}\ne 0 \quad\mbox{if}\quad r\ne r',\qquad \langle\varphi_r|\varphi_r\rangle=\sum_k |b_{r k}|^2=1.
\eea
In its turn, the orthonormalization condition for the subset $|\psi_r\rangle$ reads
\bea\label{norm-cond-psi}
\langle\psi_r|\psi_{r'}\rangle=\sum_k a_{r k} a^*_{r' k}=\delta_{rr'}.
\eea

Now, let us look closer at the expression (\ref{Fmn-cor}), whose numerator can be cast in more expanded form:
\bea\label{num}
\nonumber
\mbox{num}\equiv\sum_r\Bigl\{\langle 1|\Omega^{\dagger}_r P_{nm}\Omega_r|1\rangle \re^{2\ri (n-m)\Phi(t)} \re^{-\beta\omega_0} \re^{\beta K}+\langle 4|\Omega^{\dagger}_r P_{nm}\Omega_r|4\rangle \re^{-2\ri (n-m)\Phi(t)} \re^{\beta\omega_0} \re^{\beta K}\\
{}+\langle 2|\Omega^{\dagger}_r P_{nm}\Omega_r|2\rangle + \langle 3|\Omega^{\dagger}_r P_{nm}\Omega_r|3\rangle\Bigr\},
\eea
while the denominator reads as
\bea\label{den}
\nonumber
\mbox{den}\equiv\sum_r\Bigl\{\langle 1|\Omega^{\dagger}_r P_{nm}\Omega_r|1\rangle  \re^{-\beta\omega_0} \re^{\beta K}+\langle 4|\Omega^{\dagger}_r P_{nm}\Omega_r|4\rangle \re^{\beta\omega_0} \re^{\beta K}\\
{}+\langle 2|\Omega^{\dagger}_r P_{nm}\Omega_r|2\rangle + \langle 3|\Omega^{\dagger}_r P_{nm}\Omega_r|3\rangle\Bigr\}.
\eea
If we choose the operators $\Omega_r$ in such a way that the last two terms in (\ref{num})--(\ref{den}) vanish, then the exponent in the two-spin correlational factor (\ref{Fmn-cor}) converts to the equations (\ref{gam_cor})--(\ref{chi_cor}), which strongly resembles the one-spin result \cite{myPRA2015,myPRA2025}.

 Using the expansions (\ref{psi-phi}) for the measurement state vectors and a definition for the operator $P_{nm}$, one can easily show that it occurs for all $n\ne m$ if
\bea\label{22-33}
\nonumber
\sum_r\langle 2|\Omega^{\dagger}_r P_{nm}\Omega_r|2\rangle=\sum_r |a_{r2}|^2 b_{rm} b^*_{r n}=0,\\
\sum_r\langle 3|\Omega^{\dagger}_r P_{nm}\Omega_r|3\rangle=\sum_r |a_{r3}|^2 b_{rm} b^*_{r n}=0.
\eea
Equations (\ref{22-33}) are satisfied simultaneously, if all the coefficients $|a_{r2}|^2$ are equal for any $r$, and ditto for the coefficients $|a_{r3}|^2$. In such a case, these factors can be taken outside of the summation sign, and the remaining expression is equal to zero due to the diagonality condition (\ref{cond-b}) for the Gram operator.
Taking into consideration the completeness conditions (\ref{norm-cond-a}), we conclude that 
\vspace{-1mm}
\bea\label{quarter}
|a_{r2}|=|a_{r3}|=\frac{1}{2} \qquad\mbox{for any}\,\,r.
\eea

The last item we have to compute is the initial density matrix (\ref{rho(0)}). We start from calculation of the off-diagonal elements of $\left[\varrho_S(0)\right]_{mn}$. Taking into consideration the normalization condition (\ref{Fm-NormCond}) and relations (\ref{GP-zero}) and (\ref{22-33}), we can present the off-diagonal elements of the reduced density matrix as 
\bea\label{rho(0)mn}
\left[\varrho_S(0)\right]_{mn}=-\frac{\sinh(\beta\omega_0) \re^{\beta K}}{\cosh(\beta\omega_0)  \re^{\beta K}+1}\,\sum_r |a_{r1}|^2 b_{rm}b^*_{rn}.
\eea
Note that the terms with $|a_{r2}|^2$ and $|a_{r3}|^2$ do not enter  (\ref{rho(0)mn}) due to the imposed conditions (\ref{22-33}) whereas the summand with $|a_{r4}|^2$ is expressed via $|a_{r1}|^2$ due to the condition (\ref{GP-zero}).

The diagonal elements of the initial density matrix look as
\bea\label{rho(0)mm}
\left[\varrho_S(0)\right]_{mm}=\frac{\sum\limits_r\sum\limits_l |a_{r l}|^2 |b_{rm}|^2 \re^{-\beta\omega_0 l} \re^{\beta l^2 K}}{\sum\limits_l \re^{-\beta\omega_0 l} \re^{\beta l^2 K}}.
\eea
First of all, let us note that the initial density matrix (\ref{rho(0)mm}) is normalized, $\sum_m\left[\varrho_S(0)\right]_{mm}=1$, since $\sum_m |b_{rm}|^2=1$ due to the normalization condition (\ref{norm-cond-phi}) while $\sum_r |a_{rl}|^2=1$ as a result of the completeness condition (\ref{norm-cond-a}). Therefore, the diagonal elements of the initial density matrix can be cast in the form
\bea\label{rho(0)mm-final}
\left[\varrho_S(0)\right]_{mm}=-\frac{\sinh(\beta\omega_0) \re^{\beta K}}{\cosh(\beta\omega_0)  \re^{\beta K}+1}\,\sum_r |a_{r1}|^2 |b_{rm}|^2+\frac{G}{4}\frac{\re^{\beta\omega_0} \re^{\beta K}+1}{\cosh(\beta\omega_0)\re^{\beta K}+1},
\eea
where the Gram operator $G$ is equal either  to identity matrix or to $\mathcal{B}(k) \delta_{kk'}$ [see equation~(\ref{cond-b})], depending on whether the vector subset $|\varphi_m\rangle$ forms the orthonormalized basis or does not. 
{Note also that despite a formal divergence of the renormalization constant $K$ at $s\ll $ and $s\gg 1$, which was discussed in detail in section~\ref{sec5}, the elements of the initial density matrix remain finite as it is easily seen from (\ref{rho(0)mn}) and (\ref{rho(0)mm-final}).
}

At the end of this Appendix, let us count the total number of parameters entering the initial density matrix $\left[\varrho_S(0)\right]_{mn}$. First of all, it depends on three squared modulus $|a_{r1}|$ (the fourth amplitude is eliminated from consideration due to the completeness condition $\sum_r|a_{r1}|^2=1$). Besides, it depends on $4\times 4=16$ complex amplitudes $b_{rm}$. However, not all of the above $16\times 2 =32$ real parameters are independent: there are 16 constrains imposed by the diagonality of the Gram operator, see equation~(\ref{cond-b}), and extra 4 constrains related to the normalization condition (\ref{norm-cond-phi}) for the measurement vectors $|\varphi_m\rangle$. 

In fact, in the two-spin system defined in the Hilbert space with a dimension  $N=4$, we deal with $M=(N-1) (2 N^2-N^2-N)=N(N-1)^2=36$ free parameters. This is essentially more than we have in the one-spin case \cite{myPRA2015} with $N=2$, where%
\footnote{The curves in the figures of \cite{myPRA2015} depend on two polar angles, which describe an orientation of the Bloch vector on the corresponding sphere: $\Theta_a$ is related to the subset $|\psi_r\rangle$ whereas $\Theta_1$ is dealt with the subset $|\varphi_r\rangle$, $r=\{1,2\}$.}  $M=2$. 
It has a two-fold impact on the eventual numerical calculations: on the one hand, we ought to introduce 36 free parameters describing the mixed initial state of the bipartite system that considerably complicates  an analysis (and a systematization) of the obtained results. On the other hand, it creates an opportunity to adjust time intervals of the maximal system purity to those of the highest concurrence or, on the contrary, to shift these time domains away from each other if it is necessary.

\bibliographystyle{cmpj}

\ukrainianpart

\title{Сепарабильність та квантова узгодженість у двоспіновій моделі з розфазуванням при різних початкових умовах}

\author[В.~В.~Ігнатюк, А.~Р.~Кузьмак, А.~І.~Сметана, К.~Самородов]{В.~В.~Ігнатюк\refaddr{label1}\refaddr{label2},
	 А.~Р.~Кузьмак\refaddr{label2},
	А.~І.~Сметана\refaddr{label2}, К.~Самородов\refaddr{label2}}

\addresses{
	\addr{label1} Інститут фізики конденсованих систем~ім.~І.~Р.~Юхновського НАН України, вул. Свєнціцького, 1, Львів, 79011, Україна
	\addr{label2} Львівський національний університет ім.~Івана Франка, вул. Університетська, 1, Львів, 79007, Україна
}

\makeukrtitle

\begin{abstract}
Дві кількісні характеристики заплутаності квантової системи --- негативність та узгодженість --- розглядаються в рамках моделі з розфазуванням, що описує взаємодію двох спінів з бозонним термостатом.
Отримано аналітичні вирази для негативності та узгодженості при певному початковому чистому стані двочастинкової системи. Також досліджено взаємозв'язок між негативністю та узгодженістю в довгочасовій границі, коли першопочатково система перебувала в довільному чистому стані за додаткової умови повної декогеренції. Розглянуто випадок, коли в системі наявні початкові кореляції, які виникають внаслідок неселективного вимірювання певного типу. Показано, що кореляційний внесок в узагальнену функ\-цію декогеренції співпадає з результатом для односпінової системи. Це відкриває хорошу перспективу для вивчення взаємозв'язку між динамікою чистоти системи та її заплутаністю.

\keywords сепарабильність, узгодженість, негативність, процеси рекогеренції та декогеренції, бозонний термостат

\end{abstract}

\end{document}